\documentclass[reprint,pra,aps,amsmath,amssymb,floatfix,superscriptaddress,longbibliography,cite]{revtex4-2}

 \usepackage{mathtools,amsmath}
\usepackage{graphicx} 
\usepackage{tikz}
\usepackage[breaklinks=true,colorlinks,citecolor=teal,linkcolor=teal,urlcolor=teal]{hyperref}
\usepackage{physics}
\usepackage{siunitx}
\usepackage{bbold}
\usepackage{soul}
\usepackage{bm}
\usepackage[normalem]{ulem}
\usepackage{times}
\usepackage{enumerate}  
\usepackage{float}
\usepackage{amssymb}
\usepackage{xcolor} 
\usepackage{soul}
\usepackage{comment}

\def\be{\begin{equation}}
\def\ee{\end{equation}}

\begin{document}
\title{Action analysis of feedback-controlled quantum systems}

\author{Adithi Ajith}
\email{ajith@chapman.edu}
\affiliation{Institute for Quantum Studies, Chapman University, Orange, California 92866, USA}
\affiliation{Schmid College of Science and Technology, Chapman University, Orange, California 92866, USA}

\author{Bibek Bhandari}
\affiliation{Institute for Quantum Studies, Chapman University, Orange, California 92866, USA}
\author{Justin Dressel}
\affiliation{Institute for Quantum Studies, Chapman University, Orange, California 92866, USA}
\affiliation{Schmid College of Science and Technology, Chapman University, Orange, California 92866, USA}
\author{Andrew N Jordan}
\affiliation{Institute for Quantum Studies, Chapman University, Orange, California 92866, USA}
\affiliation{Schmid College of Science and Technology, Chapman University, Orange, California 92866, USA}
\affiliation{The Kennedy Chair in Physics, Chapman University, Orange, California 92866, USA}
\affiliation{Department of Physics and Astronomy, University of Rochester, Rochester, New York 14627, USA}

\begin{abstract}
Feedback control can stabilize a quantum system to a target state by adjusting dynamics in real time based on measurement outcomes. We present a stochastic action analysis of feedback stabilization for a continuously monitored two-level quantum system, which highlights its geometric structure in phase space. We compare feedback protocols based on the dynamics obtained via ensemble averaging and extremizing the stochastic action to obtain the most likely path (MLP). In the ideal case of Markovian dynamics, the feedback induces a singular phase-space structure that sharply localizes trajectories near a pure target state. We show that feedback protocols optimized along the MLP provide enhanced stabilization of individual trajectories compared to the ensemble-averaged case at short times of the order of characteristic measurement time, offering a clear advantage in transient dynamics, while both approaches converge in the long-time limit. Under strong dephasing, MLP-based control likewise yields improved short-time stabilization and higher modal and average fidelities, with its advantages being most pronounced in the transient regime. Our results establish stochastic action analysis as a framework for uncovering the geometric and trajectory-level mechanisms underlying quantum feedback, while highlighting ensemble-averaged control as a more robust and practical strategy for long-time stabilization.

\end{abstract}
\maketitle

\section{Introduction}

Quantum feedback control has been widely studied in quantum physics and now serves as a framework for stabilizing and manipulating quantum systems across a range of platforms~\cite{ Jordan_Siddiqi_2024,Wiseman_Milburn_2009,Wiseman_1993,  Wiseman_1994, zhang_2017,toth_2012}. Unlike coherent feedback control \cite{Yamamoto_2014,toth_2012}, which processes information through direct interaction with a quantum controller, measurement-based feedback control~\cite{Jordan_Siddiqi_2024,Albarelli_2024,jacobs_2006} relies on quantum measurements and the associated quantum trajectories to regulate system dynamics in real time, accounting for the stochastic backaction inherent in the measurement process. By conditioning control operations on measurement outcomes, feedback control can be used for state stabilization \cite{Patti_2017,Greenfield_2024}, error correction \cite{Ahn_2002, Ahn_2003,Sarovar_2004} measurement engines~\cite{bhandari_2023,yanik_2022,erdman_2025} and entanglement generation \cite{Campagne_2018,Shankar_2013,Schwartz_2016}.

A variety of theoretical and experimental approaches have been developed to describe and process continuous quantum measurements, including stochastic master equations~\cite{Patti_2017,mirrahimi_2015,Jacobs_2006a,Andersson_2022,Wiseman_Milburn_2009}, stochastic path-integral and action-based formalisms~\cite{Mensky_1993,Chantasri_2013,Wei_2008,Caves_1986}, quantum Bayesian methods ~\cite{Korotkov_2002, Korotkov_2016}, and others~\cite{Koolstra_2022}. The stochastic master equation description captures the evolution of the density matrix and provides access to ensemble-averaged dynamics under continuous measurement. On the other hand, the stochastic path-integral approach, as introduced in Ref.~\cite{Chantasri_2013}, describes continuous measurement by representing the joint evolution of the system and measurement record as an effective phase-space path integral, which enables identification of most-likely measurement-conditioned trajectories. Recently, Ref~\cite{Lewelle_2024} showed that the stochastic path-integral approach developed in Ref~\cite{Chantasri_2013} can be used to study Zeno dragging of a qubit along the most-likely path (MLP). This was extended to a general quantum system in Ref~\cite{Karmakar_2026} reformulating the stochastic path integral using a state-costate approach.

Previous works on feedback stabilization of continuously monitored quantum systems have addressed steady-state behavior and local stability near target states \cite{Patti_2017,Wiseman_1994}. Ref.~\cite{Greenfield_2024} demonstrated stabilization of two-qubit entanglement from arbitrary initial error states using dynamically decoupled active feedback, thereby achieving global convergence to the desired entangled state. Results have also established global stability using Lyapunov-based methods for stochastic quantum dynamics \cite{deVries_2007,azodi_2021,Cardona_2018}. However, these approaches are primarily focused on convergence guarantees and stability conditions, and typically do not emphasize a detailed dynamical-systems characterization of stochastic trajectory organization across the state space or the influence of feedback and noise on global flow structure and pathwise behavior. The phase-space description based on stochastic action~\cite{Jordan_Siddiqi_2024} offers a complementary perspective by organizing trajectories according to their likelihood and identifying the most probable dynamical pathways.

In this work, we study a continuously monitored two-level quantum system with linear feedback~\cite{Jordan_Siddiqi_2024,zhang_2017,Greenfield_2024,Mitchison_2021,Wiseman_Milburn_2009} designed to stabilize a chosen target state~\cite{Patti_2017}. The control is updated in real time from the stochastic measurement record and implemented as a linear function of the measurement readout. While feedback has previously been incorporated into the stochastic path integral formalism to study the stabilization of Rabi oscillations and their correlation functions \cite{Chantasri_2015}, here we use an extended formulation of the stochastic path-integral framework that includes the feedback explicitly to perform a detailed analysis of the resulting stochastic phase-space structure. In particular, we characterize the dominant dynamical flows that govern trajectory evolution and use this phase-space picture to motivate control strategies based on MLP. We focus on the distinction between ensemble-averaged stabilization and stabilization based on MLP, and compare the resulting dynamics. Ensemble-averaged control describes the evolution of the mean state under feedback, while MLP analysis identifies the trajectory that maximizes the probability of a given evolution under continuous measurement. The MLP arises as the saddle point of the stochastic action obtained by extremizing over both the system variables and the measurement record \cite{Chantasri_2013,Weber_2014}. Along this path, the stochastic record takes its most probable value at each instant, resulting in an effective deterministic evolution.

We investigate how ideal Markovian feedback shapes the phase-space structure and thus the MLP, and how dephasing affects the resulting stabilization. We find that feedback based on MLP improves stabilization of individual trajectories at short times, while it converges to the ensemble-averaged dynamics in the long-time limit. In the presence of dephasing, we find that the MLP method can achieve higher purity than ensemble-averaged dynamics by leveraging information in the most-likely stochastic record.

The remainder of this paper is organized as follows. In Sec.~\ref{sec:feeback_control}, we introduce the framework for feedback control in continuously monitored quantum systems and review the stochastic master equation describing the dynamics. In Sec.~\ref{sec:phase_space}, we develop the action principle-based phase-space formalism and derive the equations governing the MLP. In Sec.~\ref{sec:feedback_stabilization}, we apply this framework to a continuously monitored two-level system with linear feedback and analyze the resulting phase-space structure. In Sec.~\ref{sec:most_likely}, we compare feedback protocols based on ensemble-averaged dynamics and most-likely paths and quantify their stabilization properties. There. we also examine the effect of dephasing on the dynamics and its impact on stabilization. Finally, in Sec.~\ref{sec:conclusion}, we summarize our results and discuss possible extensions.

\section{Feedback control in continuously monitored quantum systems}
\label{sec:feeback_control}
\begin{figure}
    \centering
    \includegraphics[width=\linewidth]{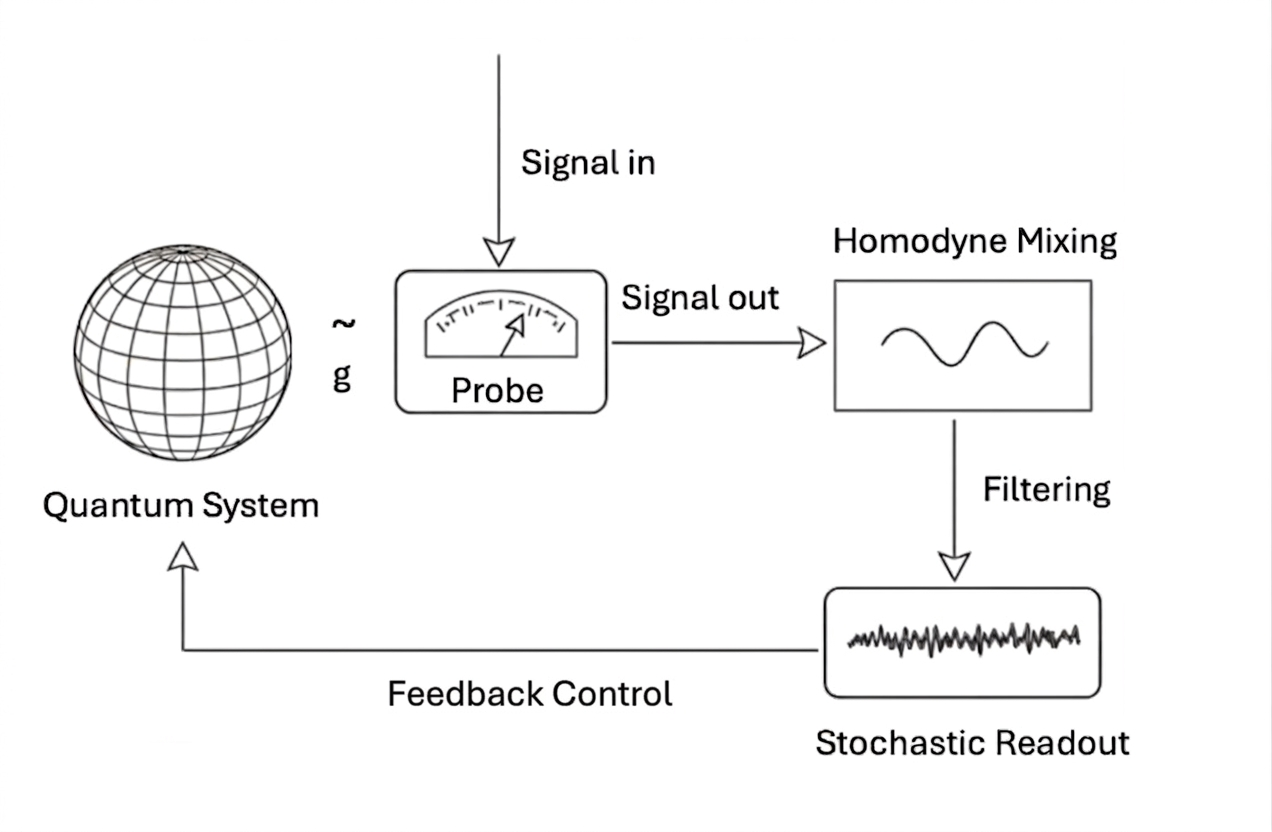}
    \caption{ A schematic of measurement-based feedback control for a quantum system. A probe is weakly coupled to the system with coupling strength g. It receives an input signal, interacts with the quantum system, and produces an output signal carrying information about the system. This output is processed via homodyne mixing and filtering to generate a stochastic readout, which is then used for feedback control applied back to the quantum system. }
    \label{fig:model}
\end{figure}

As illustrated in Fig.~\ref{fig:model}, we study a continuously monitored quantum system subject to real-time feedback control. For a density matrix $\hat{\rho}(t)$ representing the quantum state at time $t$, the infinitesimal state update over a duration $dt$ is given by the stochastic map 
\begin{equation}
\hat{\rho}(t+dt) =\frac{\hat{U}_{dt}\hat{M}_{r_t}\hat{\rho}(t)\hat{M}_{r_t}^{\dagger}\hat{U}_{dt}^{\dagger}}{\textrm{Tr}[\hat{M}_{r_t}^{\dagger}\hat{M}_{r_t}\hat{\rho}(t)]}.
\label{eq:update}
\end{equation}
 Here, $\hat{M}_{r_t}$ denotes the Kraus operator associated with the measurement process and depends on the discrete stochastic measurement readout $r_t$. The readout $r_t$ is obtained from the detector signal collected during the finite time window $[t,t+dt]$, by integrating or averaging the detector output over this interval. In order to obtain a measurement outcome $r_t$, the system is coupled to a probe subsystem, which is initially prepared in a ready state $\ket{p_t}$ and subsequently measured after the interaction. If $\hat{U}_{\mathrm{int}}$ denotes the unitary evolution generated by the system-probe interaction Hamiltonian for time $dt$, and $\ket{r_t}$ denotes the post-selected probe state corresponding to the recorded outcome $r_t$, then the Kraus operator is defined as the partial matrix element $\hat{M}_{r_t} = \langle r_t|\hat{U}_{\mathrm{int}}|p\rangle$.

Thus, $\hat{M}_{r_t}$ describes the conditional action of the measurement on the system, given the initial preparation and final measurement of the probe. For a Gaussian detector, the corresponding Kraus operator takes the form 
\begin{equation}
    \hat{M}_{r_t} = \Bigl(\frac{dt}{2\pi \tau}\Bigr)^{1/4}\exp\Bigl[-\frac{dt}{4\tau}(r_t-\hat{L})^2\Bigr],
    \label{eq:Kraus}
\end{equation}
with $\hat{L}$ being the observable that is measured.

We implement real-time feedback control by introducing a control Hamiltonian $\hat{H}_c(r_t)= \sum_jf_j(r_t)\hat{C}_j$, where the control amplitudes are determined by the stochastic measurement readout $r_t$ and each $\hat{C}_j$ acts on the system degrees of freedom. We assume that the feedback loop operates on a timescale much shorter than the characteristic timescale of the uncontrolled system dynamics. Consequently, the evolution generated by the system Hamiltonian $\hat{H}_s$ during a single measurement-feedback cycle is negligible, and the unitary evolution over the interval $dt$ is dominated by the feedback Hamiltonian. Thus, the unitary operator $\hat{U}_{dt}$ takes the form \begin{equation}
    \hat{U}_{dt} = \exp{-i\hat{H}_c(r_t)dt/\hbar}.
\end{equation}

This timescale separation allows the measurement-induced state update and the feedback operation to be treated sequentially within each time step, with the measurement first conditioning the system state on the observed readout and the subsequent unitary implementing the corresponding feedback action, as given in Eq.~(\ref{eq:update}).The feedback Hamiltonian is not required to commute with $\hat{L}$, allowing the measurement record to be used to actively modify the measured observable through the feedback control. 

In the time-continuum limit, as $dt \to 0$, the discrete readout $r_t$ obtained by averaging the detector output over the interval $[t,t+dt]$ can be represented as a time-dependent measurement record $r(t)$ whose deterministic part approaches the instantaneous expectation value $\langle\hat L\rangle_t$, while the detector noise in the averaged signal scales as $1/\sqrt{dt}$. Since the integrated noise over an interval $dt$ scales as $\sqrt{dt}$, it can be represented by a Wiener increment $dW_t=\sqrt{dt} \; \xi_t$, with $\xi_t$ a zero-mean, unit-variance Gaussian variable, giving \begin{equation}
    r(t)dt = \langle\hat L\rangle_t + \sqrt{\tau}dW_t.
\end{equation}
The continuous-time stochastic evolution is formulated in the Itô sense, where the Wiener increment satisfies the Itô rules $dW_t^2=dt$, $dW_t\;dt=0$, and $dt^2=0$. Throughout this work, we consider only Markovian feedback, where the control at time $t$ depends solely on the instantaneous measurement outcome $r(t)$, enabling the systematic derivation of the stochastic master equation (SME) governing the conditional evolution of the system under continuous monitoring. We also assume that the feedback Hamiltonian $\hat{H}_c(t)$ is linear in $r(t)$, i.e $\hat{H}_c(r(t)) = \hat{C}_0 + \hat{C}_1 r(t)$. Therefore, from Eq.~(\ref{eq:update}), we get the following Itô stochastic master equation under Markovian feedback
\begin{multline}
d\hat{\rho} = 
- \frac{i}{\hbar} [\hat{C}_0, \hat{\rho}]\, dt
+ \frac{1}{4\tau}\mathcal{D}[\hat{L}]\, \hat{\rho}\, dt+ \frac{1}{\hbar^2} \mathcal{D}[\hat{C}_1]\hat{\rho}\, dt\\
-\frac{i}{2\hbar \sqrt{\tau}}[\hat{C}_1,\{\hat{L},\hat{\rho}\}]dt
 - \frac{i}{\hbar} [\hat{C}_1, \hat{\rho}]\, dW_t + \frac{1}{2\sqrt{\tau}} \mathcal{H}[\hat{L}]\, \hat{\rho}\, dW_t,
\label{eq:eom}
\end{multline}
where the superoperators $\mathcal{D}[\hat{L}]$ and $\mathcal{H}[\hat{L}]$ are defined as
$\mathcal{D}[\hat{L}] \hat{\rho} = \hat{L} \hat{\rho} \hat{L}^{\dagger} - \frac{1}{2} \{\hat{L}^{\dagger} \hat{L}, \hat{\rho} \}$ 
and 
$\mathcal{H}[\hat{L}] \hat{\rho} = \hat{L} \hat{\rho} + \hat{\rho} \hat{L}^{\dagger} - \langle \hat{L} + \hat{L}^{\dagger} \rangle_t \hat{\rho}$, 
$\{\cdot,\cdot\}$ denotes the anticommutator, and $\langle \hat{L} \rangle_t = \mathrm{Tr}[\hat{L} \hat{\rho}(t)]$. 

The Itô formalism treats the Wiener increment $dW_t$ as independent of the measurement record and system state up to time $t$, with $\langle dW_t\rangle=0$. Consequently, when averaging the stochastic master equation over many realizations, the terms proportional to $dW_t$ vanish, directly yielding the ensemble-averaged master equation \cite{Patti_2017}.

\subsection{Phase space analysis of feedback control}
\label{sec:phase_space}

Individual trajectories are stochastic and correspond to distinct realizations of the measurement record, making a direct phase-space analysis challenging. We therefore focus on the most-likely path (MLP), which provides a well-defined representative trajectory for characterizing the underlying phase-space structure. This path also provides a natural basis for control design: optimizing the control along the most-likely realization targets the dominant dynamical behavior, while the stochastic nature of the dynamics is retained through the ensemble of possible trajectories. To this end, in this section, we employ the stochastic path-integral formalism~\cite{Jordan_Siddiqi_2024, Chantasri_2013} to derive the equations of motion governing the MLP.

We consider quantum trajectories over a finite sequence of discrete time steps of duration $\delta t$, beginning from the initial state $q_0=q_I$ at $t=0$ and terminating at the final state $q_N=q_F$ at $t=N\delta t$. Let $\{q_k\}$ denote the sequence of generalized coordinate vectors along a trajectory, and let $\{r_k\}$ denote the corresponding sequence of stochastic measurement readouts. The probability distribution function (PDF) for a trajectory~\cite{Chantasri_2013} can then be written as
\begin{equation}
P(\{r\},\{q\}) =
\prod_{k=0}^{N-1} P(r_k\mid q_k)
=
\exp\Bigg[
\sum_{k=0}^{N-1}\ln P(r_k\mid q_k)
\Bigg],
\end{equation}
where $P(r_k\mid q_k)$ is the conditional probability of obtaining the stochastic readout $r_k$ at time step $k$, given by
\begin{equation}
P(r_k\mid q_k)
=
\mathrm{Tr}\left[
\hat{M}_{r_k}\hat{\rho}_k
\hat{M}_{r_k}^{\dagger}
\right].
\end{equation}
The trajectory probability is maximized subject to the prescribed initial and final coordinates and the dynamical constraints. Since the logarithm is a monotonic function, this is equivalently formulated as maximizing the log-likelihood $\sum_k\ln P(r_k\mid q_k)$. Introducing Lagrange multipliers $p_k$ to enforce the discrete dynamics, the corresponding discrete action functional is
\begin{multline}
\mathcal{S}_{\mathrm{d}} =
\sum_{k=0}^{N-1}
\Big[
\ln P(r_k\mid q_k)
+ p_k\big(
q_{k+1}-q_k
-\mathcal{F}(q_k,r_k)\;\delta t
\big)
\Big],\\
q_0=q_I,\quad q_N=q_F,
\label{eq:discrete action}
\end{multline}
where $\mathcal{F}(q_k,r_k)$ denotes the discrete dynamical map governing the evolution from $q_k$ to $q_{k+1}$ as a function of the state and measurement readout. On trajectories satisfying the dynamical constraints, the Lagrange-multiplier terms vanish, leaving $\mathcal{S}_{\mathrm{d}}$ proportional to the log-likelihood of the trajectory. Thus, the constrained maximum of $\mathcal{S}_{\mathrm{d}}$ corresponds to the most-likely trajectory.

Rearranging terms in Eq.~(\ref{eq:discrete action}) yields
\begin{equation}
\mathcal{S}_{\mathrm{d}}=
\sum_{k=0}^{N-1}
\Big[
p_k(q_{k+1}-q_k)
-
h_k(q_k,p_k,r_k)\,\delta t
\Big],
\end{equation}
where we define
\begin{equation}
h_k(q_k,p_k,r_k)
=
p_k\mathcal{F}(q_k,r_k)
-
\ln P(r_k\mid q_k).
\end{equation}

Within the saddle-point approximation, the discrete action $\mathcal{S}_{\mathrm{d}}$ is stationary with respect to the path variables. Varying $\mathcal{S}_{\mathrm{d}}$ independently with respect to the conjugate variables $p_k$, the coordinates $q_k$, and the measurement readouts $r_k$ yields the discrete saddle-point equations
\begin{subequations}
\begin{align}
\frac{\partial \mathcal{S}_{\mathrm{d}}}{\partial p_k}=0
&\quad\Rightarrow\quad
q_{k+1}-q_k
=
\delta t\,
\frac{\partial h_k(q_k,p_k,r_k)}{\partial p_k},
\label{eq:discrete_q}
\\
\frac{\partial \mathcal{S}_{\mathrm{d}}}{\partial q_k}=0
&\quad\Rightarrow\quad
p_k-p_{k-1}
=
-\delta t\,
\frac{\partial h_k(q_k,p_k,r_k)}{\partial q_k},
\label{eq:discrete_p}
\\
\frac{\partial \mathcal{S}_{\mathrm{d}}}{\partial r_k}=0
&\quad\Rightarrow\quad
\frac{\partial h_k(q_k,p_k,r_k)}{\partial r_k}
=
0.
\label{eq:discrete_r}
\end{align}
\end{subequations}
Here, the variation with respect to $q_k$ applies to the interior points $k=1,\ldots,N-1$, whereas the variations with respect to $p_k$ and $r_k$ apply to $k=0,\ldots,N-1$, since the endpoint coordinates are fixed at $q_0=q_I$ and $q_N=q_F$. In the continuous-time limit, $\delta t\rightarrow0$, we identify $q_k\rightarrow q(t)$, $p_k\rightarrow p(t)$, and $r_k\rightarrow r(t)$, and define the continuous stochastic Hamiltonian $\mathcal{H}(q,p,r)$ from the appropriate continuum limit of $h_k$. Replacing the finite differences by time derivatives then gives
\begin{align}
\dot{q}
&=
\frac{\partial \mathcal{H}}{\partial p},
\qquad
\dot{p}
=
-\frac{\partial \mathcal{H}}{\partial q},
\qquad
\frac{\partial \mathcal{H}}{\partial r}
=
0,
\label{eq:HEOM}
\end{align}
where $\mathcal{H}$ is the stochastic Hamiltonian associated with the MLP.

The auxiliary variable $r$ is then eliminated by solving the latter expression in Eq.~(\ref{eq:HEOM}) to get the most likely readout $r^* = r(q,p)$, which is then substituted back into the stochastic Hamiltonian giving an effective Hamiltonian depending only on $(q,p)$. In the 1D case, we can simplify the effective Hamiltonian $\mathcal{H}(q,p)$ to express it as a quadratic function of the conjugate variable $p$, \begin{equation}
    \mathcal{H}(q,p) = a(q)p^2 + b(q)p + c(q),
    \label{eq:H}
\end{equation}
such that the Hamilton's equations give the optimal-path dynamics
    \begin{align}
        \dot{q} &= 2 a(q) p + b(q),\nonumber \\
\dot{p} &= -a'(q) p^2 - b'(q) p - c'(q).
    \label{eq:HE}
    \end{align}

The effective Hamiltonian $\mathcal{H}(q,p)$ is autonomous, i.e., it has no explicit time dependence. Consequently, along any solution of Hamilton's equations, $\mathcal{H}$ is conserved,
\begin{equation}
    \frac{d\mathcal{H}}{dt}
    =
    \frac{\partial \mathcal{H}}{\partial q}\dot{q}
    +
    \frac{\partial \mathcal{H}}{\partial p}\dot{p}
    =
    0.
\end{equation}
Thus, each stationary trajectory lies on a constant-energy level set
$\mathcal{H}(q,p)=E$, where $E$ is the conserved value of the Hamiltonian along that trajectory. These level sets define the phase portrait in the $(q,p)$ plane, while Hamilton's equations determine the direction of motion along each level set.

When the final time is not prescribed, the transition time is varied along with the path variables as part of the optimization. For the MLP, stationarity with respect to this free transition time imposes the transversality condition $\mathcal{H}(q_F,p_F)=0$. Since $\mathcal{H}$ is conserved along the trajectory, the Hamiltonian must therefore vanish at every point, giving $E=\mathcal{H}(q,p)=0$. Thus, in the free-final-time formulation, the most-likely trajectory connecting the prescribed initial and final coordinates lies on the zero-energy manifold of the effective Hamiltonian, with the transition time determined by the trajectory rather than fixed a priori.

Analyzing the phase space structure of feedback stabilization for quantum trajectories provides powerful insights beyond local calculations \cite{thompson_2002} as we show in the next section. It allows us to visualize the “capture zone,” identifying the basin of attraction where the feedback is strong enough to trap the quantum system at the target state. At the same time, mapping the effective energy landscape gives a global view of stability, revealing both stable and unstable fixed points as well as the nature of their stability and potential barriers in the dynamics. Importantly, this perspective also enables predictions of real-world robustness, showing how trajectories respond to perturbations and helping to identify parameter regimes where feedback control is most effective. How these dynamics manifest in practice will be explored in the next section, using a paradigmatic example of a continuously monitored two level system.

\section{Feedback stabilization of a two-level system}
\label{sec:feedback_stabilization}

We now apply the general formalism introduced in the previous section to a concrete example of a two-level system subject to continuous $\hat{\sigma}_z$ measurement, with the objective of stabilizing the qubit at a chosen target state  based on the corresponding stochastic readout. A possible physical implementation is a transmon qubit dispersively coupled to a microwave resonator, which acts as the measurement apparatus for the dispersive energy measurement \cite{Gambetta_2008,Patti_2017}. Following previous works \cite{Patti_2017,Jordan_Siddiqi_2024,zhang_2017,Greenfield_2024,Mitchison_2021,Wiseman_Milburn_2009}, we focus here on linear feedback control introduced through the control Hamiltonian
\begin{equation}
\hat{H}_c(t) = -\hbar \tilde \Delta(t)\frac{\hat{\sigma}_x}{2},
\label{eq:CH}
\end{equation}
with $\tilde \Delta(t) = \Delta_0 + \Delta_1 r(t)$, where $\Delta_0$ sets the constant Rabi frequency, and the feedback term $\Delta_1 r(t)$ provides a modulation determined by the time-dependent measurement record $r(t)$.

We now derive the MLP equations under the feedback protocol
given in Eq.~(\ref{eq:CH}) using the stochastic path-integral formalism
developed in the previous section. Since the measured observable is in the
computational ($Z$) basis, the corresponding Kraus operator is given by
Eq.~(\ref{eq:Kraus}) with $\hat{L}=\hat{\sigma}_z$. The MLP
represent a smooth, deterministic trajectory through Hilbert space that
specify the optimal route between prescribed quantum states. We can
therefore expand the discrete state evolution to first order in $\delta t$.
Specifically, using the measurement probability
$P(r_k|q_k)=\mathrm{Tr}[\hat{M}_{r_k}\hat{\rho}_k\hat{M}_{r_k}^{\dagger}]$
and the state update in Eq.~(\ref{eq:update}), we obtain the corresponding
dynamical map $\mathcal{F}(q_k,r_k)$ from the normalized state update. 
Substituting this map into the stochastic Hamiltonian and applying
Hamilton's equations in Eq.~(\ref{eq:HEOM}) in the continuum limit, together with the saddle-point
condition $\partial\mathcal{H}/\partial r=0$, yields the MLP
equations. Writing
$\hat{\rho}=\frac{1}{2}(\hat{I}+\vec{u}\cdot\hat{\sigma})$, with
$\vec{u}=(x,y,z)$, these equations are
\begin{align}
    \dot{x} &= -\frac{xzr}{\tau}, \qquad
    \dot{y} = -\frac{yzr}{\tau} + \tilde{\Delta} z, \nonumber\\
    \dot{z} &= \frac{(1-z^2)r}{\tau} - \tilde{\Delta} y,
    \label{eq:xyzdot}
\end{align}
where $\tilde{\Delta}=\Delta_0+\Delta_1 z$, and $r$ denotes the
most-likely measurement readout determined by the saddle-point condition.

We restrict our analysis to pure state dynamics and choose the generalized coordinate system such that the initial state is $(0, y_0, z_0)$, where $y_0 = \sin{\theta_0}$ and $z_0 = \cos{\theta_0}$. This allows us to choose our target state $(0, y_s, z_s)$ at which we want to stabilize the system using the target Bloch angle $\theta_s$. Thus, the generalized coordinate $ q = \theta$ evolves according to 
\begin{equation}
     \dot{\theta} = \Delta_0 + r\bigg(\Delta_1 - \frac{\sin\theta}{\tau}\bigg).
\end{equation}
From the effective Hamiltonian, ${\cal H} (\theta,p_\theta)$, obtained using Eq.~(\ref{eq:H}), we can identify the coefficients $a(\theta), b(\theta)$ and $c(\theta)$ as
\begin{align}
a(\theta) = \frac{1}{2\tau} \big(\Delta_1 \tau - \sin\theta \big)^2,~~c(\theta) = - \frac{\sin^2\theta}{2\tau} ,\nonumber \\
b(\theta) = \Delta_0 + \frac{\cos\theta}{\tau} \big(\Delta_1 \tau - \sin\theta \big).
\label{eq:abc}
\end{align}  
This allows us to find the stochastic energy $(E)$ from Eq.~(\ref{eq:H}) since $\mathcal{H}(\theta,p_\theta) = E$ is a constant of motion.

\begin{figure}[t]
        \includegraphics[width=\linewidth]{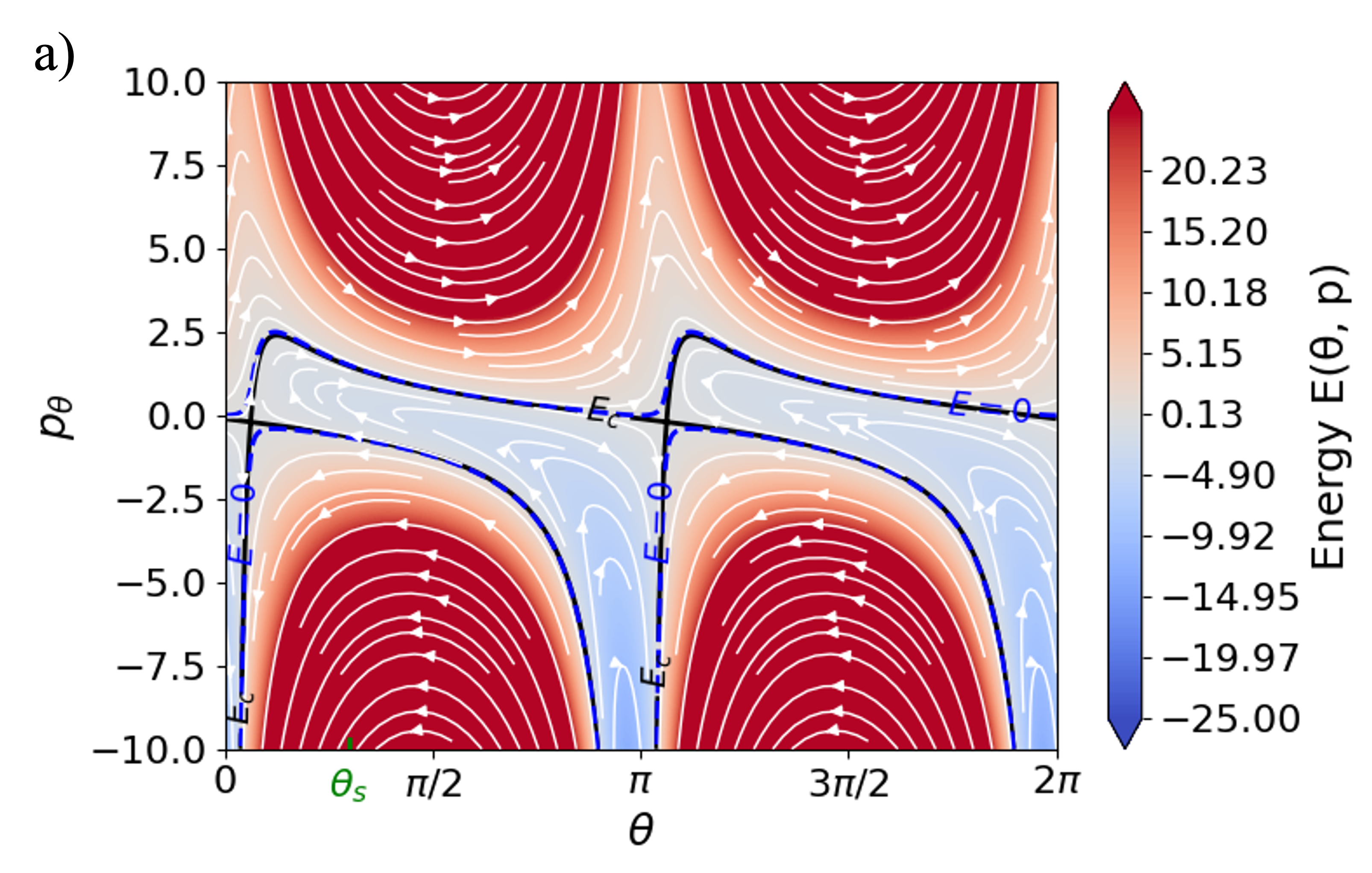}
    \vspace{3mm}
        \includegraphics[width=\linewidth]{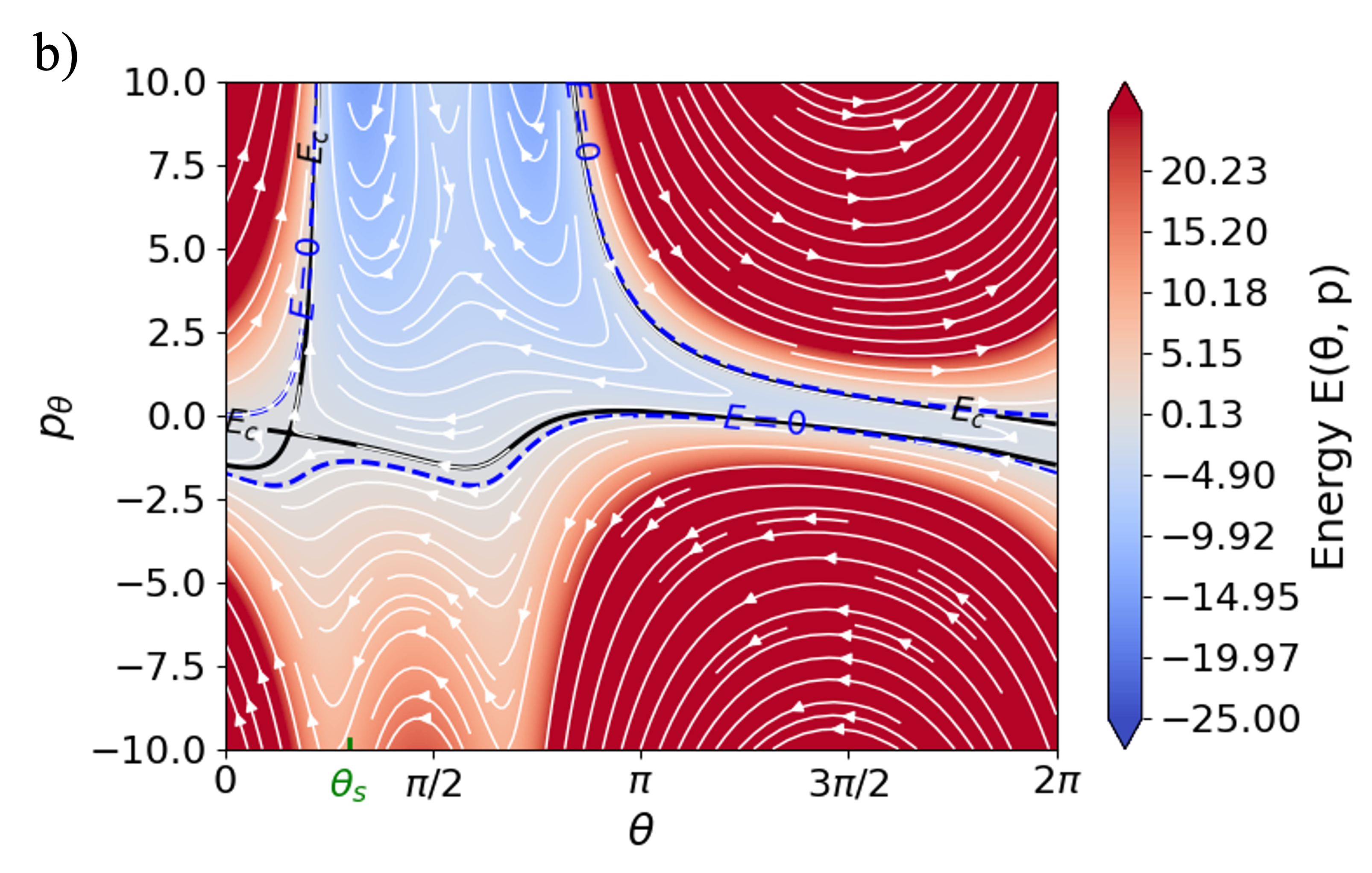}
    \caption{ Phase portraits of the stochastic energy in doubled state space, without feedback (top, a) and with linear feedback (bottom, b). Coloring indicates increasing unitless energy from minimum (blue) to maximum (red). The black curve corresponds to the critical energy $E = E_c$, the blue curve shows zero energy $E = 0$, and the stabilized Bloch angle is set to $\theta_s = 3\pi/10$, marked in green. For the no-feedback case (top, a), the parameters are $\Delta_0 = 0.2\,\tau$ and $\Delta_1 = 0$. For the linear-feedback case (bottom, b), the parameters are $\Delta_0 = -\sin(2\theta_s)/(4\tau)$ and $\Delta_1 = \sin\theta_s/\tau$. In the presence of linear feedback, trajectories of $p_\theta$ diverge to create a deep well that traps the target state $\theta_s$, illustrating the feedback-induced stabilization of the system.}
    \label{fig:phase_portait}
\end{figure}

 We follow the procedure of Ref.~\cite{Chantasri_2013} to plot the phase portrait of the MLP under the above dynamics in Fig.~\ref{fig:phase_portait} by choosing the values of $\Delta_0$ and $\Delta_1$ to stabilize the ensemble average at the target state $\theta_s$. To this end, we first take the ensemble average of Eq.~\ref{eq:eom}, using $\langle dW\rangle=0$, and then impose the stabilization condition on the resulting ensemble-averaged equation~\cite{Patti_2017}. The $E=0$ curve (blue dashed) corresponds to the MLP, while the curve $E = E_c$ (black solid) forms a separatrix that divides the phase portrait into regions of bounded and unbounded motion. Specifically, if $E(\theta)$ is defined as the energy threshold derived from the vanishing discriminant of the quadratic $p_\theta$, then the critical energy $E_c$ is the global minimum of this function, $E_c = \min_{\theta} E(\theta)$, ensuring that $p_\theta$ remains real-valued across the entire domain. Comparing the two phase portraits, one in the absence of feedback (top, a) and the other in the presence of a linear feedback (bottom, b) chosen to stabilize the ensemble average at the target state $\theta_s$, we observe a clear change in the phase-space structure. With the introduction of feedback, the regions spanning $0$ to $\pi$ and $\pi$ to $2\pi$ reorganize to form a deep well that effectively confines the system at $\theta_s$. This behavior is associated with the divergence of the costate $p_{\theta}$ on the $E=0$ curve as $\theta \rightarrow \theta_s$.

\section{Most-likely feedback control}
\label{sec:most_likely}

Up to this point, we have examined the phase-space structure of the MLP resulting from ensemble-averaged stabilization of the Bloch coordinate $\theta$ at a prescribed value $\theta_s$. In that analysis, the feedback parameters $\Delta_0$ and $\Delta_1$ were chosen to stabilize the ensemble on average. However, controlling quantum trajectories based on their ensemble average is not always optimal. In any statistical distribution, the mean is sensitive to outliers, whereas the mode better reflects the typical behavior under given conditions. This is especially important when dealing with transient dynamics in single-shot experiments such as quantum memory, where the probability of success is more relevant than average performance. In such cases, a more effective strategy is to design control protocols based on the most likely evolution of the quantum system.

We now examine which values of the feedback parameters $\Delta_0$ and $\Delta_1$ most-likely stabilize the system at the target Bloch coordinate $\theta_s$. To address this, we first consider a simple case of ideal Markovian feedback applied to the pure-state dynamics as considered in Sec.~\ref{sec:feedback_stabilization}.

We infer from Fig.~\ref{fig:phase_portait} that the parameter $\Delta_0$ shifts the momentum minima $p$ and tilts the energy landscape, with effects that depend on the quadrant of $\theta$, leading to translations or inversions of the action portrait without significantly changing its overall shape. On the other hand, the parameter $\Delta_1$ appears via $(\Delta_1 \tau - \sin\theta)$ in the coefficients $a(\theta)$ and $b(\theta)$, controlling the curvature and linear-$p$ terms. The stationary momentum
\begin{equation}
p^*(\theta) = -\frac{b(\theta)}{2a(\theta)}
\label{eq:p}
\end{equation}
minimizes the Hamiltonian. When $\Delta_1 \tau \approx \sin\theta$, $a(\theta)\to 0$, causing $p^*(\theta)$ to diverge at $\theta = \theta_s$, thus reconfiguring the constant energy manifold. The sign of $\Delta_1$ determines the $\theta$ regions of these divergences: for $\Delta_1>0$, critical angles with $\sin\theta = \Delta_1 \tau > 0$ produce pronounced wells or additional extrema; for $\Delta_1<0$, mirrored features occur where $\sin\theta<0$. When $\Delta_1 = 0$, $p^*(\theta)$ is regular except at $\theta = 0,\pi$. Thus, $\Delta_1$ shapes which $\theta$ regions experience strong phase-space deformation.

Expanding about $\theta_s$ with $\theta = \theta_s + \varepsilon$ and $|\varepsilon| \ll 1$, where $\sin \theta_s = \Delta_1 \tau$, we obtain
\begin{align}
&\Delta_1 \tau - \sin\theta \approx -\varepsilon \cos\theta_s,
\quad 
a(\theta) \approx C \varepsilon^2,\notag\\
& a'(\theta) \approx 2 C \varepsilon, \; 
b(\theta) \approx b_0 + b_1 \varepsilon,
\end{align}
with $C = \cos^2\theta_s/(2\tau)$, $b_0 = \Delta_0$, $b_1 = -\cos^2\theta_s/\tau$. Substituting into Eqs.~(\ref{eq:HE}) yields
\begin{equation}
p = \frac{\dot{\theta}-b_0-b_1\varepsilon}{2 C \varepsilon^2} \sim \varepsilon^{-2}, 
\quad 
\dot{p} \sim \varepsilon^{-3},
\end{equation}
provided the numerator $\dot{\theta}-b_0-b_1\varepsilon$ does not vanish at the same rate as the denominator. This reflects a singularity of the Hamiltonian manifold induced by the vanishing of the quadratic coefficient $a(\theta)$ at the target state. Consequently, the Hamiltonian becomes locally linear in momentum, and he resulting geometric reorganization of the zero-energy manifold produces a region of rapidly increasing action cost for fluctuations approaching $\theta_s$. By folding the phase space such that the MLP leads into a deep well at $\theta_s$, the feedback ensures the cost of escaping that well becomes effectively infinite, thereby exponentially suppressing target crossings and achieving effective stabilization.

This motivates choosing $\Delta_1=\sin\theta_s/\tau$, as it positions the singular structure of the Hamiltonian at the prescribed target coordinate $\theta_s$. Thus, rather than producing an arbitrary deformation of the phase space, this choice allows the feedback to shape the zero-energy manifold specifically around the desired stabilization point, guiding the MLP toward the target.

Although the singularity condition determines the critical value of $\Delta_1$, it cannot provide the corresponding value for $\Delta_0$, which enters only through the numerator of $p^*(\theta)$. Its determination therefore requires numerical analysis, incorporating constraints beyond the local divergence condition.

\begin{figure}[t]
    \centering
    \includegraphics[width=\linewidth]{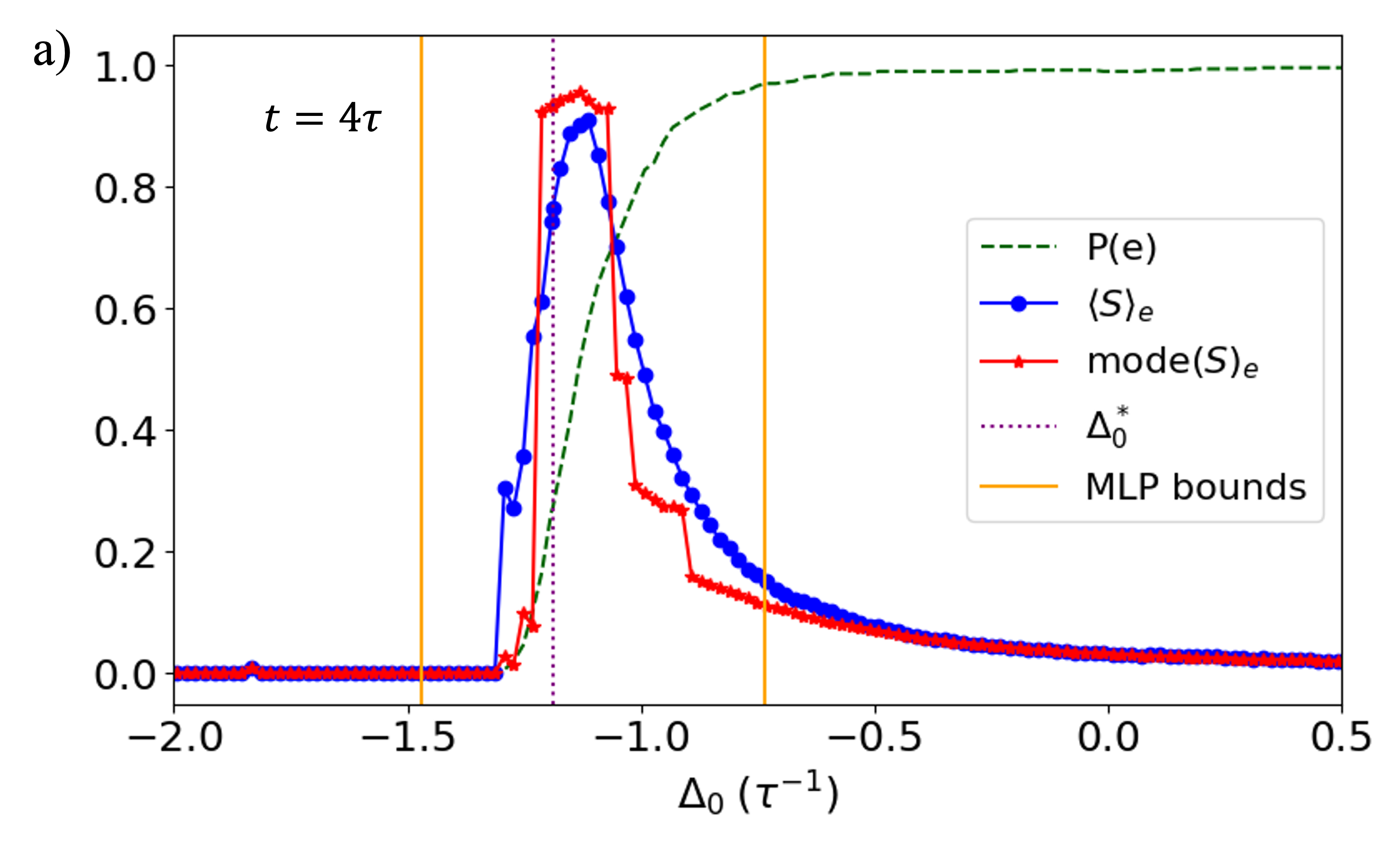}
    \includegraphics[width=\linewidth]{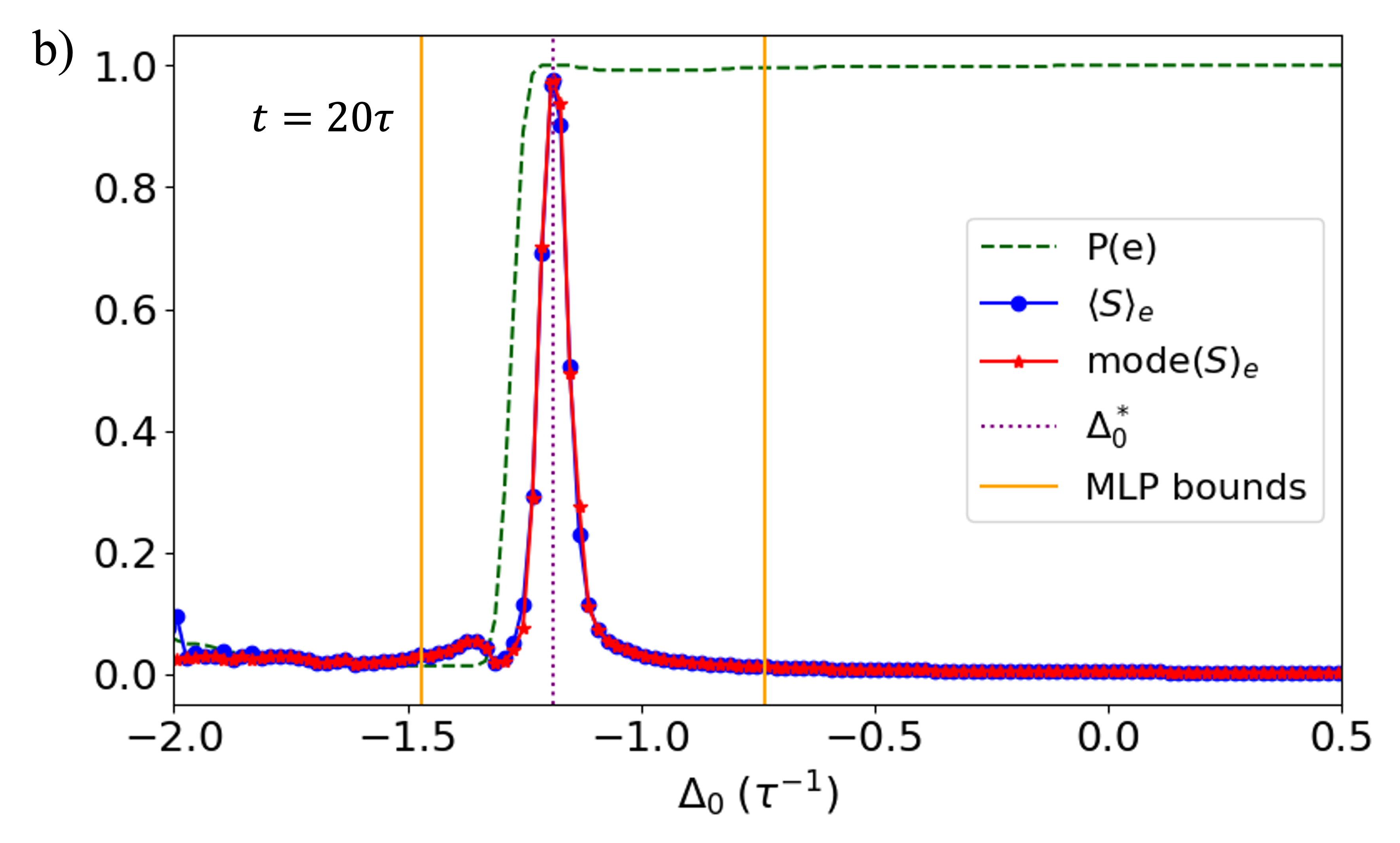}
    \caption{Comparison of entry probability (green-dashed), mean stability (blue-circles), and mode stability (red-star) as functions of the feedback tuning parameter $\Delta_0$ for $\epsilon = 0.01$. Data is shown for two total simulation times: $t=4\tau$ (top, a) and $t=20\tau$ (bottom, b). The vertical dashed purple line indicates the ensemble average prediction $\Delta_0^*$. Solid yellow lines delineate the range of $\Delta_0$ values that stabilize the MLP at $\theta_s$. }
    \label{fig:rms_stability}
\end{figure}

We find the optimum value of $\Delta_0$ and quantify the effect of the feedback parameters near $\theta_s$ by generating stochastic trajectories from $\theta_0 = \pi/10$. The minimum time required to reach $\theta_s = 3\pi/10$ with the parameter values used is approximately $t=3.9\tau$. We use two metrics to capture the full dynamics of the control process: the entry probability $P_e(\epsilon)$ determines the success rate of trajectories reaching the target state $\theta_s$, while the stability metric $S(\epsilon)$ quantifies the feedback's effectiveness in trapping and stabilizing those trajectories within the stability band. The entry probability is defined as the fraction of the total ensemble that successfully enters a stability band of radius $\epsilon$ around the target at least once
\begin{equation}
    P_e(\epsilon)= \frac{\#_{\rm entered}}{\#_{\rm total}}
\end{equation}
where $\#_{\rm entered}$ is the number of trajectories that satisfy $|\theta(t) - \theta_s| \leq \epsilon$ at any time $t \le T$. For each trajectory that successfully reaches the target, the stability metric $S(\epsilon)$ measures its residence time. It is defined as the proportion of time the system remains within the $\epsilon$-neighborhood after its first entry ($t_{\rm entry}$)
\begin{equation}
    S(\epsilon) = \frac{1}{T - t_{\rm entry}} \int_{t_{\rm entry}}^{T} \mathbb{1}_{\{|\theta(t) - \theta_s| \leq \epsilon\}} dt,
\end{equation}
where $\mathbb{1}_{\{|\theta(t) - \theta_s| \leq \epsilon\}}$ is the indicator function defined as 
\begin{equation}
\mathbb{1}_{\{|\theta(t) - \theta_s| \leq \epsilon\}} =
\begin{cases}
1 & \text{if } |\theta(t) - \theta_s| \leq \epsilon \\
0 & \text{otherwise}.
\end{cases}
\end{equation}
In our discrete implementation, this is the ratio of time steps spent inside the $\epsilon$-ball to the total number of steps remaining in the simulation after the first successful encounter. A value of $S(\epsilon)=1$ indicates perfect trapping, while $S(\epsilon) \approx 0$ suggests the trajectory immediately drifted away.

Figure~\ref{fig:rms_stability} illustrates the influence of the feedback parameter $\Delta_0$ on the system's ability to reach and remain at the target state $\theta_s$ for $\epsilon = 0.01$. Specifically, it compares the entry probability, the likelihood that a trajectory reaches the $\epsilon$-neighborhood, as well as the mean and mode of the stability metric $S(\epsilon)$, which quantify the duration of residence within that neighborhood against $\Delta_0$ values for different total evolution times $T = n\tau$. We see that in the long-time limit ($t = 20\tau$), stability is maximized at the optimal value $\Delta_0^*$ predicted by the ensemble-averaged approximation, for both the mean and the mode. By contrast, at shorter times ($t = 4\tau$), the MLP exhibits transient stabilization over a broader range of $\Delta_0$.

Increasing the stability band radius $\epsilon$ broadens the peaks in the mean and mode of $S(\epsilon)$ as functions of $\Delta_0$, reflecting the relaxed requirement for trajectories to remain close to the target state. Meanwhile, the entry probability $P_e(\epsilon)$ remains close to unity, indicating that most trajectories successfully reach the target neighborhood.

\subsection{Effect of dephasing}
\label{sec:effect_dephasing}


In this section, we extend the analysis to include finite dephasing time $T_2$ as the only non-ideality, while assuming $T_1\rightarrow\infty$ and perfectly efficient measurements, $\eta=1$. This allows us to isolate the effect of pure dephasing on the MLP dynamics. In the ideal case
considered above, the state update over a time step $dt$ is given by
Eq.~(\ref{eq:update}). To incorporate pure dephasing, we modify this update
by applying the dephasing operation $\varepsilon_{T_2}$ to the
post-measurement state over the same time interval. Thus, the state update
becomes
\begin{equation}
\hat{\rho}(t+dt)
=
\varepsilon_{T_2}\!\left[
\frac{\hat{U}_{dt}\hat{M}_{r_t}\hat{\rho}(t)
\hat{M}_{r_t}^{\dagger}\hat{U}_{dt}^{\dagger}}
{\mathrm{Tr}[\hat{M}_{r_t}^{\dagger}\hat{M}_{r_t}\hat{\rho}(t)]}
\right],
\label{eq:update_dephasing}
\end{equation}
where $\varepsilon_{T_2}$ describes pure dephasing over the time interval
$dt$, characterized by the dephasing time $T_2$. To first order in $dt$,
this introduces the dephasing contribution
\begin{equation}
\left.\dot{\hat{\rho}}\right|_{T_2}
=
-\frac{1}{4T_2}
[\hat{\sigma}_z,[\hat{\sigma}_z,\hat{\rho}]],
\label{eq:dephasing}
\end{equation}
which leaves the populations unchanged while damping the transverse
components of the Bloch vector. We then apply the same stochastic
path-integral procedure as in the previous section to this modified state
update.
\begin{figure}[t]
    \centering
    \includegraphics[width=1.0\linewidth]{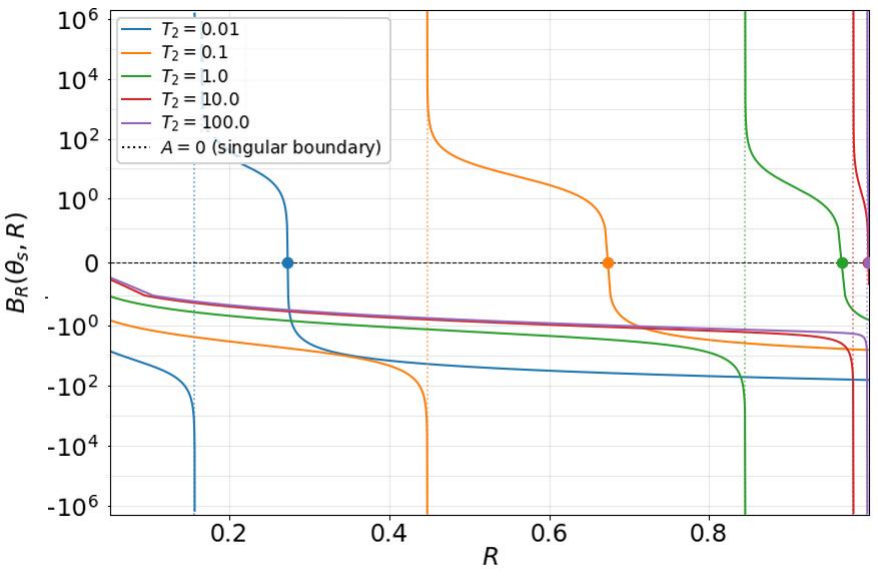}
    \caption{{Radial velocity \(B_R(\theta_s,R)\) as a function of the Bloch radius \(R\) for different dephasing times \(T_2\), at fixed \(\tau=0.2\) and \(\theta_s=3\pi/10\). The vertical dotted lines indicate the singular points \(R=R_{\mathrm{ens}}\), determined by the condition \(\Delta_1\tau-\sin\theta_s/R=0\), which separate the two branches of the constrained dynamics. Colored markers indicate the zeros \(R=R_*\) on the branch \(R>R_{\mathrm{ens}}\), where the radial velocity vanishes and the radial costate diverges according to the MLP condition. These radii determine the limiting purity \(\mathcal{P}_*=(1+R_*^2)/2\). As \(T_2\) increases, \(R_*\) approaches unity, indicating that weaker dephasing allows stabilization at increasingly higher purity.}}
    \label{fig:radial_dynamics}
\end{figure}
The finite dephasing time allows the state to move inside the Bloch sphere,
so that, for dynamics confined to the $yz$ plane, it is convenient to
parameterize the state as
\begin{equation}
y=R\sin\theta,\qquad z=R\cos\theta,
\end{equation}
where the purity is
\begin{equation}
\mathrm{Tr}(\hat{\rho}^2)=\frac{1+R^2}{2}.
\end{equation}
Transforming the resulting MLP equations into these
coordinates gives
\begin{equation}
\dot{R} = \dot{y}\sin\theta + \dot{z}\cos\theta = -\frac{R\sin^2\theta}{T_2} + \frac{r\cos\theta}{\tau}(1-R^2),
\end{equation}
and \begin{equation}
\dot{\theta} = \frac{\dot{y}\cos\theta - \dot{z}\sin\theta}{R} = -\frac{\sin\theta \cos\theta}{T_2} + \tilde{\Delta} -\frac{r\sin\theta}{R\tau}
\end{equation}

Following the procedure outlined in Sec.~\ref{sec:phase_space}, the stochastic Hamiltonian in quadratic form can be expressed as,
\begin{equation}
\mathcal{H}(\theta, p_\theta, R, p_R) = a_\theta p_\theta^2 + b_\theta p_\theta + a_R p_R^2 + b_R p_R + c + d p_\theta p_R,
\label{eq:HT2}
\end{equation}
where $a_\theta, b_\theta, a_R, b_R, c,$ and $d$ are functions of the Bloch angle $\theta$ and the Bloch radius $R$. Compared to the Hamiltonian in Eq.~(\ref{eq:H}), this expression exhibits a modified structure in which the effective phase space is doubled, with generalized coordinates $q = (\theta, R)$ and costate  coordinates $p = (p_\theta, p_R)$. This enlargement arises due to the inclusion of finite $T_2$, which reduce the purity of the quantum states.

The Hamiltonian in Eq.~(\ref{eq:HT2}) contains the mixed term $d p_\theta p_R$, that couples the costate coordinates. Consequently, the dynamics are no longer independent in the two phase-space directions: each costate contributes to the evolution of both generalized coordinates. This coupling reflects an effective mixing of dynamical modes induced by finite dephasing through the presence of an off-diagonal term in the quadratic form of the Hamiltonian. The resulting equations of motion are
\begin{align}
    \dot{\theta} &= 2a_\theta p_\theta + b_\theta + d p_R,\nonumber \\
    \dot{R} &= 2a_R p_R + b_R + d p_\theta .
\end{align}

\begin{figure*}[t]
\centering
\includegraphics[width= 1.0\linewidth]{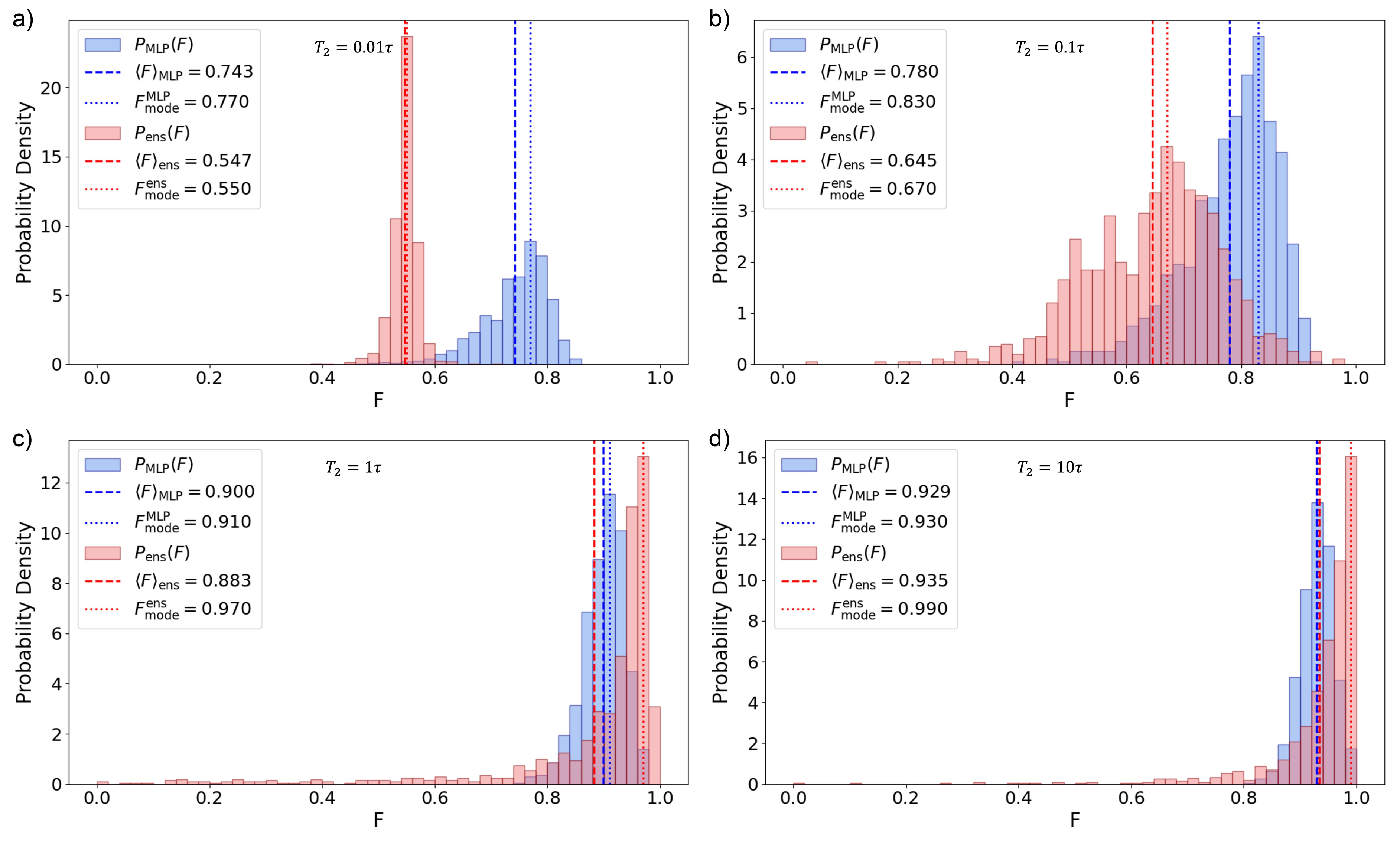}
\caption{Comparison of the mean fidelity $\expval{F}$ and mode fidelity $F_{\textrm{mode}}$ relative to the target state $\theta_s$ achieved using randomly generated trajectories under MLP-based (blue) and ensemble-averaged (red) feedback control for different values of $T_2$ for a sufficiently short evolution time of $T = 0.5 \tau$. The probability distributions of fidelities $P(F)$ for the MLP-based and ensemble-averaged protocols are shown by the blue and red histograms, respectively, while the corresponding mean and mode fidelities are indicated by the dashed and dotted lines.}
   \label{fig:comparison}
\end{figure*}

Our objective is to maximize the purity while stabilizing the system at $\theta = \theta_s$. This corresponds to determining the maximum achievable value of $R$ along admissible trajectories subject to the constraints $E = 0$ (MLP) and $\dot{\theta} = 0$ at $\theta = \theta_s$. From the explicit form of the coefficients for the system considered here, we see that
\begin{equation}
    2a_R - \frac{d^2}{2a_\theta} = 0,
    \label{eq:degeneracy}
\end{equation}
which signals a degeneracy in the quadratic form governing $(p_\theta, p_R)$. Hence, the stationary condition $\dot{\theta}=0$ at $\theta = \theta_s$ does not uniquely determine both costates, but instead defines a one-parameter family of solutions,
\begin{equation}
p_\theta = -\frac{b_\theta}{2a_\theta} - \frac{d}{2a_\theta} p_R,
\label{eq:los}
\end{equation}
with $p_R$ remaining unconstrained  due to the degeneracy of coefficients given in Eq.~(\ref{eq:degeneracy}). Substituting Eq.~(\ref{eq:los}) with Eq.~(\ref{eq:degeneracy}) into Eq.~(\ref{eq:HT2}), the quadratic contribution in $p_R$ cancels, yielding an effective linear Hamiltonian on the constrained manifold
\begin{equation}
     h(\theta, R, p_R) = B_R (\theta,R)\; p_R + C (\theta,R),
     \label{eq:reducedH}
\end{equation}
with 
\begin{align}
        B_R (\theta,R) = b_R - \frac{db_\theta}{2a_\theta},~~~
        C (\theta,R) = c-\frac{b_\theta^2}{4a_\theta}
        \label{eq:BR}.
\end{align}
The reduced form of Hamiltonian further implies $\dot{R} = {\partial h}/{\partial p_R} = B_R.$ For the parameter regime considered here, we find numerically that $C(\theta,R)<0$, and the MLP condition $E=0$ requires
$p_R = -C(\theta,R)/B_R(\theta,R),$ which is well defined only when $B_R(\theta,R)\neq 0$. As $B_R(\theta,R)\rightarrow 0$, $p_R$ diverges, indicating that no finite-costate satisfying $E=0$ can be continued beyond this point. Thus, analogous to the ideal case, where target-state stabilization is associated with a divergence of the costate, we identify the condition $B_R(\theta_s,R)=0$ as the corresponding singularity condition for MLP stabilization at finite dephasing times.

To illustrate the effect of finite dephasing on the constrained MLP dynamics, we plot the radial velocity \(B_R(\theta_s,R)\) as a function of the Bloch radius \(R\) for different values of the dephasing time \(T_2\), as shown in Fig.~\ref{fig:radial_dynamics}. For each value of \(T_2\), the feedback parameters \(\Delta_0\) and \(\Delta_1\) are determined according to the ensemble-averaged stabilization protocol, such that the ensemble-averaged state is stabilized at the target angle \(\theta_s\) (see Ref.~\cite{Patti_2017} for details of the derivation). The vertical dotted lines indicate the singular points \(R=R_{\mathrm{ens}}\), determined by the condition \(\Delta_1\tau-\sin\theta_s/R=0\), where the radial velocity diverges. These singularities separate two branches of the constrained dynamics and originate from the feedback parametrization.

On the branch \(R>R_{\mathrm{ens}}\), the radial velocity exhibits a zero crossing at \(R=R_*\), where \(B_R(\theta_s,R_*)=0\). Since the MLP condition requires \(p_R=-C/B_R\), this zero crossing corresponds to a divergence of the radial costate, identifying the limiting radius for MLP stabilization. We observe that \(R_*\) increases with the dephasing time \(T_2\), approaching unity in the weak-dephasing limit. Consequently, the maximum achievable purity, \(\mathcal{P}_*=(1+R_*^2)/2\), increases with \(T_2\) and approaches unity as \(T_2\rightarrow\infty\). These results demonstrate that the costate-divergence criterion for identifying the limiting MLP stabilization condition persists in the presence of finite pure dephasing.


For fixed values of $\tau$ and $T_2$, we numerically determine the control parameters $\Delta_0$ and $\Delta_1$ by solving $B_R(\theta_s,R)=0$ while maximizing $R$. The resulting controls stabilize the system along the MLP at the maximum purity allowed by the MLP stabilization criterion. Figure~\ref{fig:comparison} compares the distributions of final-state fidelities obtained from ensembles of stochastic trajectories under MLP-based and ensemble-average feedback control. We consider four representative coherence times: $T_2/\tau=0.01$ in panel (a), $T_2/\tau=5$ in panel (b), $T_2/\tau=0.1$ in panel (c), and $T_2/\tau=1.0$ in panel (d). For each trajectory, the fidelity with the target pure state is calculated from the final Bloch vector according to
\begin{equation}
    F = \frac{1}{2}( 1 + y(T)\sin \theta_s +z(T) \cos \theta_s).
\end{equation}

The blue and red histograms show the probability densities obtained using MLP-based and ensemble-average control, respectively. The dashed lines indicate the mean fidelities, while the dotted lines indicate the corresponding modal fidelities. We find that the relative performance of MLP-based and ensemble-average control depends strongly on both the coherence time and the total evolution time. For sufficiently short evolution times (\(T<\tau\)), MLP-based control can achieve higher mean and modal fidelities than ensemble-average control, particularly under strong dephasing (\(T_2=0.01\tau\) and \(0.1\tau\)). However, this advantage does not persist as the total evolution time increases. For longer evolution times, the MLP-based approach exhibits a substantially broader distribution of final-state fidelities, indicating a loss of robustness and a significant probability of obtaining poor-fidelity outcomes. Consequently, its performance deteriorates relative to ensemble-average control, which provides more reliable results over a wider range of evolution times. This broadening arises because deviations from the most-likely trajectory accumulate over time, making the final-state fidelity increasingly sensitive to individual noise realizations and reducing the robustness of MLP-based control. Increasing the coherence time further favors ensemble-average control, which can outperform MLP-based control in both mean and modal fidelities. These results demonstrate that the apparent advantage of MLP-based control is restricted to a short-time regime and that its effectiveness is strongly limited by the broad distribution of fidelities at longer evolution times. Thus, ensemble-average control offers a more robust strategy when the total evolution time is not sufficiently short.



\section{Conclusion}
\label{sec:conclusion}
In this work, we developed a phase space framework for analyzing feedback control in continuously monitored quantum systems using a stochastic action principle. By extending the stochastic path integral formalism in \cite{Chantasri_2013} to include linear Markovian feedback, we derived equations governing the most likely trajectories and used them to characterize the phase space structure of the feedback controlled dynamics. For a continuously monitored two level system with linear feedback, we showed that the phase space description provides a complementary perspective on stabilization beyond local analyses. In the absence of dephasing, the feedback generates a singular structure in phase space, associated with a divergence of the conjugate momentum at the target state. This feature leads to the formation of a deep well that confines trajectories near the desired Bloch angle and explains the stabilization mechanism in geometric terms.

We then compared feedback strategies based on ensemble averaged dynamics and the most-likely path (MLP). We found that control based on the MLP yields improved stabilization of individual realizations at finite times on the order of a few $\tau$, while both approaches converge to the same optimal parameters at longer times, $t \gg \tau$. This distinction highlights the importance of considering trajectory level behavior in situations where transient performance is relevant. In the presence of finite dephasing, the dynamics acquire an additional degree of freedom associated with the Bloch radius, leading to a coupled phase space description. We identified a degeneracy in the effective Hamiltonian that constrains the admissible trajectories and determines the accessible range of purity. Within this framework, we derived the condition for stabilizing the system at the target state along the MLP. Comparison with the ensemble-averaged limit shows that, under strong dephasing, MLP-based control can achieve higher modal and average fidelities over short, transient evolution times. However, this advantage diminishes at longer times, as the fidelity distribution broadens, reducing the robustness of MLP-based control.

These results show that a phase space approach based on stochastic action provides a useful perspective for understanding feedback stabilization in quantum systems. The MLP advantage is therefore restricted to short evolution times (\(T<\tau\)), particularly in the strong-dephasing regime, where it can achieve higher mean and modal fidelities than ensemble-average control. At longer evolution times, the MLP fidelity distributions broaden and develop a more pronounced low-fidelity tail, indicating increased sensitivity to individual noise realizations. Overall, these findings highlight the potential of MLP-based control for short-time stabilization, while ensemble-averaged control offers an advantage in terms of robustness across different evolution times and noise realizations. The framework developed here can be extended for analysis to more general settings, including multi-level systems, and systems with additional noise channels. While our current focus centers on quantum state stabilization, this formalism is equally applicable to broader feedback control scenarios. In these contexts, the intricate interplay between measurement, control, and stochastic dynamics can give rise to rich and complex dynamical structures.

\section*{ACKNOWLEDGMENTS}
This work was supported by the John
Templeton Foundation Grant ID 63209. We thank Tathagata Karmakar, Philippe Lewalle and Marko M. {\'C}osi{\'c} for helpful discussions.

\end{document}